\documentclass[3p,11pt]{elsarticle}
\usepackage{threeparttable,booktabs,tabularx}
\usepackage[fleqn]{amsmath}
\usepackage{cases}
\usepackage{multirow}
\usepackage{xcolor}
\usepackage[normalem]{ulem}
\usepackage{tabularx}
\usepackage{siunitx}
\usepackage{comment}
\usepackage{algorithm}
\usepackage{algpseudocode}
\usepackage{algorithmicx}
\usepackage{grffile}
\usepackage{rotating}
\usepackage{array}
\usepackage{lineno}
\usepackage{hyperref}
\usepackage{makecell}
\usepackage{graphicx,enumerate}
\usepackage{amssymb}
\usepackage{bm,amsmath}
\usepackage{amsthm}
\newtheorem{theorem}{Theorem}
\newtheorem{lemma}{Lemma}
\allowdisplaybreaks  % Allow equations to break across pages
\usepackage{subfigure}
\usepackage{caption,color}
\usepackage{threeparttable}
\usepackage{subeqnarray}
\usepackage{multirow}
\usepackage{lscape}
\usepackage{rotating}
\usepackage{graphics}
\floatname{algorithm}{Algorithm}
\usepackage{epstopdf}
\journal{}

\biboptions{numbers,sort&compress} % 压制引用，[1,2,3]--> [1-3]

\begin{document}
	
\begin{frontmatter}

\title{A proof of fast convergence of the nonlinear general synthetic iterative scheme for kinetic equations}

\author[sustech]{Chenrui Liu} % \ead{12031255@mail.sustech.edu.cn}
\author[hnu]{Qunyi Mei}
\author[hnu]{Liang Chen} 

\author[sustech]{Lei Wu\corref{mycorrespondingauthor1}}
\ead{wul@sustech.edu.cn}

\cortext[mycorrespondingauthor1]{Corresponding author}
\address[sustech]{Department of Mechanics and Aerospace Engineering, Southern University of Science and Technology, 518055 Shenzhen, China}
\address[hnu]{School of Mathematics, Hunan University, 410082 Changsha, China}

\begin{abstract}
The general synthetic iterative scheme (GSIS) has recently emerged as an efficient approach for obtaining steady-state solutions to the Boltzmann kinetic equation, overcoming the slow convergence that plagues conventional iterative schemes in the near-continuum flow regime \cite{su2020can}. Its rapid convergence has previously been proven for the linear setting \cite{su2020fast}. Here we prove the fast convergence of the nonlinear GSIS. First, we demonstrate that the high-order stress and energy flux extracted from the kinetic step are Lipschitz-continuous functions of the current macroscopic state. Second, we prove that the macroscopic synthetic equations, which are used to guide the evolution of mesoscopic kinetic equation, are locally well-posed and that the updated macroscopic state depends Lipschitz continuously on these high-order terms. Finally, applying the Banach fixed-point theorem in the truncated Fourier space, we establish the rapid local convergence of nonlinear GSIS for small Knudsen number $\varepsilon$. That is, the error decay rate per iteration scales as $O(\varepsilon^2)$ when the steady flow velocity differs from the sonic speed, and as $O(\epsilon)$ at sonic speed.
Both analytical predictions are supported by numerical simulations.
\end{abstract}


\end{frontmatter}

\section{Introduction}\label{sec:1}

Accurate prediction of rarefied gas flows is essential for modern engineering applications, including space exploration, inertial confinement fusion, and EUV lithography. When rarefaction effects become prominent, the Navier–Stokes–Fourier (NSF) equations fail to describe gas flows accurately, which calls for a kinetic treatment based on the Boltzmann equation. For instance, one is typically interested in the steady-state solution of the following Bhatnagar–Gross–Krook (BGK) model equation \cite{Bhatnagar1954}:
\begin{equation}\label{BGK}
  v_x \partial_x f( x,\bm v) = \frac{1}{\tau} \left( \mathcal{M}[\bm V] - f( x,\bm v) \right),
  \quad \text{with} \quad 
   \mathcal{M}[\bm V]( x, \bm v) = \frac{\rho}{(2\pi T)^{3/2}} \exp\left( -\frac{|\bm c|^2}{2T} \right).
\end{equation}
Here, $f( x, \bm v)$ is the distribution function at spatial position $x$ and molecular velocity $\bm v=(v_x,v_y,v_z)^{\top} \in \mathbb{R}^3$, $\tau=\varepsilon /\rho{}T^{1-\omega}$ is the relaxation time ($\varepsilon$ is the Knudsen number and $\omega$ is the viscosity index), and the Maxwellian distribution $\mathcal{M}[\bm V]$ is determined by the macroscopic state $\bm V=(\rho,u,T)^{\top}$, where the density $\rho$, flow velocity $u$, and temperature $T$ are defined as:
\begin{equation}
  \rho = \int_{\mathbb{R}^3} f \,\mathrm{d} \bm v, \qquad \rho u = \int_{\mathbb{R}^3} v_x f \,\mathrm{d} \bm v, \qquad \rho E = \frac{1}{2} \int_{\mathbb{R}^3} |\bm v|^2 f \,\mathrm{d} \bm v,
\end{equation}
with $\bm c = \bm v - (u,0,0)^{\top}$ the peculiar velocity,  $E = \frac{3}{2}T + \frac{1}{2} u^2$ the specific total energy, and  $p = \rho T$ the pressure. Without loss of generality, we consider only a one-dimensional spatial coordinate.  

A standard approach to solving Eq.~\eqref{BGK} is the conventional iterative scheme (CIS):
\begin{equation}
  \label{eq:cis-kinetic-update}
  v_x \partial_x f^{*} = \frac{1}{\tau^n} \left( \mathcal{M}[\bm V^{n}] - f^{*} \right),
\end{equation}
where the superscript $n$ denotes the iteration step, $\mathcal{M}[\bm V^{n}]$ is the equilibrium distribution function evaluated from $\bm V^{n}$, and the superscript $*$ denotes the distribution function in the next iteration step.
Numerical results demonstrate that CIS converges within dozens of iterations for large \(\varepsilon\). For small \(\varepsilon\), or for flows in the near-continuum regime, however, the iteration count rises sharply with \(1/\varepsilon^2\)~\cite{wang2018comparative}. This slow convergence is also confirmed by Fourier stability analysis for linear flows, where the error decay rate $q_n:= |E_{n+1}|/|E_{n}|$ scales as \(1-\varepsilon^2/2\)~\cite{su2020fast}, where $E_n$ denotes the error at the $n$-th iteration.

The general synthetic iterative scheme (GSIS) is developed to overcome the slow convergence of CIS~\cite{su2020can,zhu2021general}.  In GSIS, when the $n$-th step flow information is known, an updated macroscopic state $\bm V^{n+1}$ is given by solving the following synthetic equations:
\begin{equation}
  \begin{aligned}
    & \partial_x \left( \rho^{n+1}u^{n+1} \right) = 0,      \\
    & \partial_x \left( \rho^{n+1}(u^{n+1})^2 + p^{n+1} + \sigma_{\mathrm{NSF}}^{n+1} + H_\sigma \right) = 0,     \\
    & \partial_x \left[ (\rho^{n+1}E^{n+1} + p^{n+1})u^{n+1} + \sigma_{\mathrm{NSF}}^{n+1}u^{n+1} + q_{\mathrm{NSF}}^{n+1} + H_E \right] = 0,
  \end{aligned}
  \label{eq:gsis-synthetic-update}
\end{equation}
where the NSF constitutive relations (i.e., the deviatoric stress $\sigma_\text{NSF}$ and heat flux $q_\text{NSF}$) and high-order terms (HoTs, $\mathcal H(f^*) = (H_\sigma,H_E)^{\top}$) are defined below:
\begin{equation}
  \begin{aligned}
    H_\sigma & = \int_{\mathbb R^3}(c_x^*)^2 f^* \,\mathrm d\bm v - p^* + \underbrace{\frac43\tau^* p^*\partial_x u^*}_{-\sigma_\text{NSF}^*}, \\          
    H_E &    = u^*H_\sigma +\int_{\mathbb R^3} c_x^*\frac{|\bm c^*|^2}{2}f^* \,\mathrm d\bm v + \underbrace{\frac52\tau^* p^*\partial_x T^*}_{-q_\text{NSF}^*},
  \end{aligned}
\end{equation}
with the macroscopic quantities $u^*$, $p^*$, and $T^*$ determined by $f^*$. Once $\bm V^{n+1}$ is obtained, the distribution function at the $(n+1)$-th iteration step is updated as
$f^{n+1}=f^{*}+\mathcal{M}[\bm V^{n+1}]-\mathcal{M}[\bm V^*]$. 

That is, the kinetic solution supplies high-order constitutive relations for the synthetic equation, while the synthetic equations—solved for steady state far more rapidly than the kinetic equation, rapidly guide the evolution of the kinetic system toward the steady state. This two-way coupling  boosts fast convergence while preserving rarefaction effects via HoTs. The GSIS has been extended from monatomic gas flows to polyatomic gases~\cite{zeng2023general}, gas mixtures~\cite{zeng2024general}, and radiation gas dynamics~\cite{zeng2026accelerated}. It outperforms the standard direct simulation Monte Carlo method~\cite{Bird1994} in computational speed~\cite{Zhang2024_GSIS}. 
Despite these successes of GSIS in numerical simulations, analytical proofs of its fast convergence have so far relied on linearization. For example, the error decay rate of GSIS for the linearized BGK equation is known to scale as \(O(\varepsilon^2)\) in the near-continuum flow regime \cite{su2020fast}. The present work is dedicated to proving the fast convergence of  nonlinear GSIS.

\section{Proof of fast convergence for nonlinear GSIS}
\label{sec:2}

We perform the convergence analysis via Fourier analysis and therefore consider a one-dimensional periodic domain $x \in \left[ 0, 2\pi \right]$, while the molecular velocity space \(\bm{v}\) remains three-dimensional. Under periodic boundary conditions, the conservation of mass, momentum, and energy uniquely determines the steady-state solution $\bm V^\infty = (\rho^\infty,u^\infty,T^\infty)^{\top}$ from the initial data $\bm V^0$:
\begin{equation}
  \begin{aligned}
    \rho^\infty & = \frac{1}{2\pi}\int\rho^0\mathrm{d}x, \quad u^{\infty} = \frac{1}{2\pi\rho^\infty}\int\rho^0u^0\mathrm{d}x, \quad T^\infty = \frac{1}{2\pi\rho^\infty}\int \left[ \rho^0T^0 + \frac{1}{3}\rho^0(u^0 - u^\infty)^2 \right]\mathrm{d}x. %+ \frac{1}{6\pi\rho^\infty}\int\frac{1}{3}\rho^0(u^0 - u^\infty)^2\mathrm{d}x.
  \end{aligned}
\end{equation}

We restrict the macroscopic variables $\bm V$ to the finite-dimensional space $V_N^3$, where
\begin{equation}
  V_N := \left\{ \phi \in L^2([0,2\pi]) \;\middle|\; \widehat \phi_k = 0 \quad \text{for all } |k| > N \right\}
\end{equation}
is the space of real trigonometric polynomials of degree at most $N$, with $\widehat{\phi}_k := \frac{1}{2\pi} \int \phi(x)e^{-\mathrm{i}kx}\,\mathrm{d}x$ denoting the $k$-th Fourier coefficient of the scalar function $\phi(x)$.

Let $B_r(\bm V^\infty)$ be the closed ball of radius $r$ centered at $\bm V^\infty$ in $V_N^3$ with respect to the $L^\infty$ norm. For any $\bm V \in B_r(\bm V^\infty)$, let $f^* = \mathcal K(\bm V)$ denote the kinetic solution given by Eq.~\eqref{eq:cis-kinetic-update} with $\bm V^n = \bm V$. By integrating Eq.~\eqref{eq:cis-kinetic-update} along the backward characteristic $x - s v_x$ over $s \in[0,S]$ and $S = 2\pi/( |v_x|)$, we obtain the following equation under the periodic condition:
\begin{equation}
  \label{eq:cis-characteristic-solution}
  f^*(x,\bm v) = \frac{1}{E(S) - 1} \int_0^S \mathcal M[\bm V](x - sv_x,\bm v)\mathrm d E(s), \quad \text{with} \quad E(s) = \exp\left( -\int_0^s \frac{\mathrm dt}{\tau(x - tv_x)} \right).
\end{equation}

For a given $\bm H = (H_\sigma,H_E)^{\top}$, let $\mathcal S(\bm H)$ denote the local solution of Eq.~\eqref{eq:gsis-synthetic-update} near $\bm V^\infty$, subject to the conservation of mass, momentum, and energy. The GSIS iteration is written as
\begin{equation}
  \bm V^{n+1} = \mathcal G(\bm V^n), \qquad \mathcal G := \mathcal S \circ \mathcal H \circ \mathcal K.
\end{equation}

In what follows, we establish the convergence of nonlinear GSIS through two lemmas. The first provides a Lipschitz estimate for \(\mathcal H \circ \mathcal K\), while the second establishes the local well-posedness and Lipschitz continuity of \(\mathcal S\). Combining these two estimates yields the convergence speed.

\begin{lemma}
   Choose $r > 0$ sufficiently small that $\rho$ and $T$ are uniformly bounded away from zero on $B_r(\bm V^\infty)$. Then there exist constants $C > 0$ and $\varepsilon_0 > 0$ such that
  \begin{equation}
    \label{eq:hot-estimate}
    \|\mathcal H(\mathcal K(\bm V_1)) - \mathcal H(\mathcal K(\bm V_2))\|_\infty \leq C\varepsilon^2 \|\bm V_1 - \bm V_2\|_\infty.
  \end{equation}
  holds for all $\bm V_1,\bm V_2 \in B_r(\bm V^\infty)$ and all $0 < \varepsilon \le \varepsilon_0$.
  \label{lem:hot-estimate}

  % For fixed $N$ and sufficiently small $r > 0$, there exists a constant $C > 0$ independent of $\varepsilon$ such that, for any $\bm V_1,\bm V_2 \in B_r(\bm V^\infty)$ and sufficiently small $\varepsilon > 0$, we have

\end{lemma}
\begin{proof}
  Write $\bm H(\bm V,\varepsilon) = \mathcal H(\mathcal K(\bm V))$. The Chapman--Enskog expansion \cite{chapman1970mathematical} yields $\bm H(\bm V,\varepsilon) = O(\varepsilon^2)$ for each fixed $\bm V$. For fixed $N$ and $r$ such that $\rho$ and $T$ are uniformly bounded from zero on close ball $B_r(\bm V^\infty)$, by analyzing the factor of Eq.~\eqref{eq:cis-characteristic-solution} and applying the Dominated Convergence Theorem, one can verify that the high-order terms $\bm H(\bm V,\varepsilon)$ depend smoothly on $(\bm V,\varepsilon)$. By compactness, all their derivatives of any fixed order are uniformly bounded on $B_r(\bm V^\infty) \times[0,\varepsilon]$. In particular,
$
    \|D_{\bm V}\partial_\varepsilon^2 \bm H(\bm V,\varepsilon)\|_{\mathrm{op}} \leq C,
$
  where $D_{\bm V}$ denotes the Fréchet derivative with respect to $\bm V$, $C$ is a constant independent of $\varepsilon$,  and $|| \cdot ||_{\mathrm{op}}$ denotes the operator norm induced by $|| \cdot ||_\infty$. Since $\bm H(\bm V,\varepsilon) \sim O(\varepsilon^2)$ and the smoothness of $\bm H(\bm V,\varepsilon)$, we have $D_{\bm V}\bm H(\bm V,0) = D_{\bm V}\partial_\varepsilon \bm H(\bm V,0) = 0$. Applying Taylor's formula with integral remainder to $D_{\bm V}\bm H(\bm V,\varepsilon)$ at $\varepsilon = 0$ yields
  \begin{equation}
    \begin{aligned}
      ||D_{\bm V}\bm H(\bm V,\varepsilon)||_\mathrm{op} & = ||D_{\bm V}\bm H(\bm V,0) + \varepsilon D_{\bm V}\partial_\varepsilon\bm H(\bm V,0) + \int_0^\varepsilon(\varepsilon - t) \bm D_{\bm V}\partial_t^2 \bm H(\bm V,t) \mathrm{d}t||_\mathrm{op}                               \\
         & = ||\int_0^\varepsilon(\varepsilon - t) D_{\bm V}\partial_t^2 \bm H(\bm V,t) \mathrm{d}t ||_\mathrm{op} \leq \int_0^\varepsilon (\varepsilon - t)\|D_{\bm V}\partial_\varepsilon^2 \bm H(\bm V,t)\|_{\mathrm{op}}\mathrm{d}t \\
          & \leq \frac{1}{2} C\varepsilon^2.
    \end{aligned}
  \end{equation}
  Finally, Eq.~\eqref{eq:hot-estimate} is proven by applying the mean value inequality.
\end{proof}

\begin{lemma}
  \label{lem:macro-inverse}
  For fixed $N$, there exists $\varepsilon_0 > 0$ such that for $0 < \varepsilon < \varepsilon_0$, the macroscopic solution map $\mathcal S$ is locally well-defined and satisfies $\mathcal S(0) = \bm V^\infty$. Moreover,
  \begin{equation}
    \label{eq:macro-inverse}
    \|\mathcal S(\bm H_1) - \mathcal S(\bm H_2)\|_\infty \leq C\|\bm H_1 - \bm H_2\|_\infty,
  \end{equation}
  provided $\|\bm H_i\|_\infty \leq \delta$. Here, $C$ and $\delta$ are positive constants independent of $\varepsilon$.
\end{lemma}
\begin{proof}

  To facilitate the Fourier analysis, we first restrict all iterates to the $N$-dimensional space of trigonometric polynomials $V_N$. For $\bm H = 0$, the constant equilibrium state $\bm V^\infty$ satisfies both Eq.~\eqref{eq:gsis-synthetic-update} and the conservation constraints. We therefore decompose $\bm V$ as $\bm V = \bm V^\infty + \delta\bm V$, where $\delta\bm V = (\delta\rho,\delta u,\delta T)^{\top} \in V_N^3$. Substituting this decomposition into the truncated form of Eq.~\eqref{eq:gsis-synthetic-update} yields the following macroscopic equations for the perturbation:
  \begin{equation}
    \label{eq:matrix-gsis-update}
    \Pi_N\partial_x\bigl( \bm A \delta\bm V - \varepsilon\bm B\partial_x \delta\bm V + \bm N(\delta\bm V) \bigr) = -\Pi_N\partial_x(0,{\bm H})^{\top},
  \end{equation}
  where $\Pi_N$ denotes the $L^2$-orthogonal projection onto $V_N$. Here, $\bm A = D\bm F(\bm V^\infty)$ is the Jacobian of the Euler flux $\bm F(\bm V) = (\rho u,\rho(u^2 + T),\tfrac12\rho u(u^2 + 5T))^{\top}$, and $\bm B$ is the NSF dissipation matrix at equilibrium:
  \begin{equation}
    \bm A = \begin{pmatrix}
              u^\infty                                    & \rho^\infty                                    & 0                            \\
              (u^\infty)^2 + T^\infty                     & 2\rho^\infty u^\infty                          & \rho^\infty                  \\
              \tfrac12 u^\infty((u^\infty)^2 + 5T^\infty) & \tfrac12\rho^\infty(3(u^\infty)^2 + 5T^\infty) & \tfrac52\rho^\infty u^\infty
            \end{pmatrix},
    \quad \bm B = (T^\infty)^\omega
    \begin{pmatrix}
      0 & 0                 & 0        \\
      0 & \tfrac43          & 0        \\
      0 & \tfrac43 u^\infty & \tfrac52
    \end{pmatrix}.
  \end{equation}
  The nonlinear remainder is
  \begin{equation}
    \begin{aligned}
      \bm N(\delta\bm V) = & \bm F(\bm V^\infty + \delta\bm V) - \bm F(\bm V^\infty) - \bm A \delta\bm V                                                                                                                                                     \\
                           & -\varepsilon\left( 0,\frac{4}{3}(T^\omega - (T^\infty)^\omega)\partial_x \delta u,\tfrac43(uT^\omega - u^\infty (T^\infty)^\omega)\partial_x\delta u + \tfrac52(T^\omega - (T^\infty)^\omega)\partial_x\delta T \right)^{\top}.
    \end{aligned}
  \end{equation}

  For a given $\bm H$, we introduce a fixed-point iteration for solving Eq.~\eqref{eq:matrix-gsis-update} by evaluating the nonlinear remainder $\bm N$ at the previous iterate. This treatment reduces Eq.~\eqref{eq:matrix-gsis-update} to a linear system for the new iterate. We denote the corresponding iteration map by $\Phi_{\bm H}$, such that a fixed point of $\Phi$, i.e., $\delta\bm V = \Phi_{\bm H}(\delta\bm V)$, is therefore an exact solution of Eq.~\eqref{eq:matrix-gsis-update}. 
  
  To show that $\Phi_{\bm H}$ is well-defined and contractive, we first analyze whether the linear system admits a unique solution. Since the estimate for its inverse depends on the Mach number of the equilibrium state, we distinguish the following two cases.

For $0 < |k| \leq N$, applying the Fourier transform to Eq.~\eqref{eq:matrix-gsis-update} yields
\begin{equation}
  \label{eq:fouier-eq}
  \bm M_k\widehat{\delta\bm V}_k = -\widehat{\bm N(\delta\bm V)}_k - (0,\widehat{\bm H}_k)^{\top}, \qquad \bm M_k = \bm A - \mathrm{i}k\varepsilon\bm B.
\end{equation}
For fixed $N$ and sufficiently small $\varepsilon$, $\bm M_k$ is a small perturbation of $\bm A$; hence, to uniquely determine $\widehat{\delta\bm V}_k$, it suffices to check that $\det\bm A \neq 0$. A direct calculation gives
\begin{equation}
  \det\bm A = \tfrac32(\rho^\infty)^2u^\infty \bigl[ (u^\infty)^2 - \tfrac53 T^\infty \bigr].
\end{equation}

  \subsection{Case 1: $u^\infty \neq 0$ and $(u^\infty)^2 \neq \tfrac53 T^\infty$}

  In this case, $\bm A$ is invertible. Since $N$ is fixed, it follows by continuity that there exists a sufficiently small $\varepsilon_0 \leq 1$ such that $|\det\bm M_k| \geq \tfrac12|\det\bm A| > 0$ for all $0 < |k| \leq N$ and $0 < \varepsilon < \varepsilon_0$. Moreover, since the adjugates of $\bm M_k$ are uniformly bounded, we obtain $\|\bm M_k^{-1}\| \leq C,$ where $C$ is independent of $k$ and $\varepsilon$.

  For $k = 0$, conservation of mass, momentum, and energy gives
  \begin{equation}
    \label{eq:macro-zero-mode}
    \widehat{\delta\bm V}_0 = \bm Q(\delta\bm V) := -\frac{1}{2\pi\rho^\infty} \int_{\mathbb T} \left( 0, \delta\rho\,\delta u, \tfrac13\rho(\delta u)^2 + \delta\rho\,\delta T \right)^{\top}\mathrm dx.
  \end{equation}

  From Eqs.~\eqref{eq:fouier-eq} and~\eqref{eq:macro-zero-mode}, we obtain the fixed-point equation $\delta\bm V = \Phi_{\bm H}(\delta\bm V)$ on $V_N^3$, where
  \begin{equation}
    \Phi_{\bm H}(\delta\bm V) = \bm Q(\delta\bm V) - \sum_{0<|k| \leq N}e^{\mathrm{i}kx}\bm M_k^{-1} \left( \widehat{\bm N(\delta\bm V)}_k + (0,\widehat{\bm H}_k)^{\top} \right).
  \end{equation}
  Each term in $\bm N$ and $\bm Q$ is at least quadratic in $\delta\bm V$ and its spatial derivatives. By Bernstein's inequality, $\|\partial_x v\|_\infty \leq N\|v\|_\infty$ for $v \in V_N$. Hence, for $\|\delta\bm V_i\|_\infty \leq r$ with $r$ sufficiently small,
  \begin{equation}
    \|\bm N(\delta\bm V_1) - \bm N(\delta\bm V_2)\|_\infty \leq Cr\|\delta\bm V_1 - \delta\bm V_2\|_\infty,\quad |\bm Q(\delta\bm V_1) - \bm Q(\delta\bm V_2)| \leq Cr\|\delta\bm V_1 - \delta\bm V_2\|_\infty
  \end{equation}
  with a constant $C$. Since $|\widehat g_k| \leq \|g\|_\infty$ and the sum contains only $2N$ modes, the uniform inverse bound yields
  \begin{equation}
    \label{eq:macro-map-bound}
    \|\Phi_{\bm H_1}(\delta\bm V_1) - \Phi_{\bm H_2}(\delta\bm V_2)\|_\infty \leq C_0 r\|\delta\bm V_1 - \delta\bm V_2\|_\infty + C_0\|\bm H_1 - \bm H_2\|_\infty,
  \end{equation}
  where $C_0$ depends only on $N$ and $\bm V^\infty$.

  To apply the Banach fixed-point theorem, we need to verify two properties of $\Phi_{\bm H}$ on $B_r$: the contraction property and the self-mapping property.

  Since $C_0$ is independent of $r$, we can choose $r > 0$ sufficiently small so that $C_0r < 1$. For convenience, we impose the stronger condition $C_0r \leq 1/2$. For any fixed $\bm H$, setting $\bm H_1 = \bm H_2 = \bm H$ in Eq.~\eqref{eq:macro-map-bound} yields
  \begin{equation}
    \|\Phi_{\bm H}(\delta\bm V_1) - \Phi_{\bm H}(\delta\bm V_2)\|_\infty \leq C_0r\|\delta\bm V_1 - \delta\bm V_2\|_\infty
  \end{equation}
  for all $\delta\bm V_1,\delta\bm V_2 \in B_r$, which establishes the contraction property.

  To establish the self-mapping property, we further choose $\delta > 0$ sufficiently small so that $C_0\delta \leq r/2$. Setting $\bm H_1 = \bm H$, $\bm H_2 = 0$, $\delta\bm V_1 = \delta\bm V$, and $\delta\bm V_2 = 0$ in Eq.~\eqref{eq:macro-map-bound} and using $\Phi_0(0) = 0$, we obtain
  \begin{equation}
    \|\Phi_{\bm H}(\delta\bm V)\|_\infty \leq C_0r\|\delta\bm V\|_\infty + C_0\|\bm H\|_\infty \leq C_0r^2 + C_0\delta \leq r
  \end{equation}
  for all $\delta\bm V \in B_r$ and $\|\bm H\|_\infty \leq \delta$. Thus, $\Phi_{\bm H}$ maps $B_r$ into itself.

  By the Banach fixed-point theorem, for each $\bm H$ satisfying $\|\bm H\|_\infty \leq \delta$, there exists a unique fixed point $\delta\bm V_{\bm H} \in B_r$ such that
  $
    \delta\bm V_{\bm H} = \Phi_{\bm H}(\delta\bm V_{\bm H})
$.
  Consequently, Eq.~\eqref{eq:matrix-gsis-update} admits a unique solution in $B_r$. Thus, the solution map $\mathcal S(\bm H) = \bm V^\infty + \delta\bm V_{\bm H}$ is locally well-defined, with $\mathcal S(0) = \bm V^\infty$.

  It remains to establish the Lipschitz continuity of $\mathcal S$ with respect to $\bm H$. For any $\bm H_1$ and $\bm H_2$ satisfying $\|\bm H_i\|_\infty \leq \delta$, let $\mathcal{S}(\bm H_i) - \bm V^\infty = \delta\bm V_i$ denote the corresponding fixed points, $i = 1,2$. Using the fixed-point identities and Eq.~\eqref{eq:macro-map-bound}, we obtain
  \begin{equation}
    \begin{aligned}
      \|\delta\bm V_1 - \delta\bm V_2\|_\infty & = \|\Phi_{\bm H_1}(\delta\bm V_1) - \Phi_{\bm H_2}(\delta\bm V_2)\|_\infty               \\
                                               & \leq C_0r\|\delta\bm V_1 - \delta\bm V_2\|_\infty + C_0\|\bm H_1 - \bm H_2\|_\infty      \\
                                               & \leq \tfrac12\|\delta\bm V_1 - \delta\bm V_2\|_\infty + C_0\|\bm H_1 - \bm H_2\|_\infty.
    \end{aligned}
  \end{equation}
  Absorbing the first term on the right-hand side into the left-hand side yields Eq.~\eqref{eq:macro-inverse}. Since $C_0$ and $\delta$ are independent of $\varepsilon$, the desired estimate follows with $C = 2C_0$.

\end{proof}

\begin{theorem}
  For fixed $N$, there exist constants $r,\varepsilon_0$ and $C$ such that for $0 < \varepsilon < \varepsilon_0$ and $||\bm V^0 - \bm V^\infty|| \leq r$, GSIS converges to $\bm V^\infty$ with
  \begin{equation}
    \label{main_conclusion}
    ||\bm V^{n+1} - \bm V^n||_\infty \leq C\varepsilon^2 ||\bm V^{n} - \bm V^{n-1}||_\infty.
  \end{equation}
\end{theorem}
\begin{proof}
  Since $\mathcal H(\mathcal K(\bm V^\infty)) = 0$ and $\mathcal S(0) = \bm V^\infty$, we have $\mathcal G(\bm V^\infty) = \bm V^\infty$. For sufficiently small $r > 0$ and any $\bm V \in B_r(\bm V^\infty)$, Lemma~1 gives $\|\mathcal H(\mathcal K(\bm V))\|_\infty \leq C\varepsilon^2 \|\bm V - \bm V^\infty\|_\infty \leq C\varepsilon^2r \leq \delta$ for sufficiently small $\varepsilon$. For any $\bm V_1,\bm V_2 \in B_r(\bm V^\infty)$, let $\bm H_i = \mathcal H(\mathcal K(\bm V_i))$, $i = 1,2$. Combining Lemmas~1 and~2, we obtain
  \begin{equation}
    \label{eq:contraction}
    \begin{aligned}
      \|\mathcal G(\bm V_1) - \mathcal G(\bm V_2)\|_\infty & = \|\mathcal S(\bm H_1) - \mathcal S(\bm H_2)\|_\infty \leq C\|\bm H_1 - \bm H_2\|_\infty \leq C\varepsilon^2 \|\bm V_1 - \bm V_2\|_\infty.
    \end{aligned}
  \end{equation}
  Choosing $\varepsilon_0$ sufficiently small such that $C\varepsilon_0^2 < 1$, we have
  \begin{equation}
    \|\mathcal G(\bm V) - \bm V^\infty\|_\infty \leq C\varepsilon^2 \|\bm V - \bm V^\infty\|_\infty \leq C\varepsilon^2r < r.
  \end{equation}
  Hence, $\mathcal G$ maps $B_r(\bm V^\infty)$ into itself and is a contraction. The Banach fixed-point theorem therefore implies that $\bm V^n$ converges to $\bm V^\infty$. Taking $\bm V_1 = \bm V^n$ and $\bm V_2 = \bm V^{n-1}$ we prove Eq.~\eqref{main_conclusion}.
\end{proof}

The convergence of the macroscopic variables further implies
the convergence of the distribution function to the equilibrium
Maxwellian $f^\infty = \mathcal M[\bm V^\infty]$.
Indeed, applying the mean value theorem to the Maxwellian
in Eq.~\eqref{eq:cis-characteristic-solution} and using the
Gaussian decay of its derivatives and the normalization of
the integration weight, we obtain
\begin{equation}
  |f^*(x,\bm v) - f^\infty(\bm v)|
  \leq C e^{-c|\bm v|^2}
  \|\bm V^n - \bm V^\infty\|_\infty,
\end{equation}
where $C$ and $c$ are positive constants independent of
$\varepsilon$ and $n$.
Taking the supremum over $(x,\bm v)$ we obtain
\begin{equation}
  \|f^* - f^\infty\|_\infty \leq C\|\bm V^n - \bm V^\infty\|_\infty.
\end{equation}
Consequently, using the distribution function correction
in the GSIS and Eq.~\eqref{eq:contraction}, we have
\begin{equation}
\label{eq:distribution-estimation}
  \begin{aligned}
    \|f^{n+1} - f^\infty\|_\infty
    &\leq \|f^* - f^\infty\|_\infty
    + \|\mathcal M[\bm V^{n+1}]
    - \mathcal M[\bm V^*]\|_\infty \\
    &\leq C\left(
    \|\bm V^n - \bm V^\infty\|_\infty
    + \|\bm V^{n+1} - \bm V^\infty\|_\infty
    \right) \\
    &\leq C(C_0\varepsilon^2)^n
    \|\bm V^0 - \bm V^\infty\|_\infty.
  \end{aligned}
\end{equation}
Hence, the distribution function also converges uniformly
to the equilibrium Maxwellian, with an asymptotic error decay rate bounded by $O(\varepsilon^2)$.

\subsection{Case 2: $u^\infty = 0$ or $(u^\infty)^2 = \tfrac53 T^\infty$}

When the Mach number is zero or unity, the Lipschitz bound in Lemma~\ref{lem:macro-inverse} increases from $C$ to $C/\varepsilon$. 
In the case of $(u^\infty)^2 = \tfrac53 T^\infty$ combining the $C/\varepsilon$ Lipschitz estimate for the macroscopic solution map $\mathcal S$ with the $O(\varepsilon^2)$ estimate in Lemma~\ref{lem:hot-estimate} yields an error decay rate of $O(\varepsilon)$.

In the case of $u^\infty = 0$, the macroscopic equations imply that \(u(x)\equiv 0\). Under this condition, the Chapman–Enskog expansion yields a sharper \(O(\varepsilon^3)\) Lipschitz bound for \(H_E\). Within the general framework established earlier, we combine the $O(\varepsilon^3)$ bound for $H_E$ with the $C/\varepsilon$ Lipschitz estimate to obtain an error decay rate of $O(\varepsilon^2)$. 
%It should be noted that, when $u^\infty=0$ but $u^{(0)}\not\equiv 0$, the error decay rate for the first GSIS iteration is bounded by $O(\varepsilon)$. From the second iteration onward, the macroscopic equations imply $u\equiv 0$, yielding an $O(\varepsilon^2)$ error decay rate. 
In fact, when $u^\infty$ is nearly zero, the flow may be linearized; the Fourier stability analysis of such flow \cite{su2020fast} shows that the error decay rate is about \(2\varepsilon^2\). This provides further support, from another angle, for the proof given in this paper.

In both cases, the error estimate in Eq.~\eqref{eq:distribution-estimation} implies that the distribution function converges at the same rate as the macroscopic variables, namely, $O(\varepsilon^2)$ at $u^\infty=0$ and $O(\varepsilon)$ at $(u^\infty)^2 = \tfrac53 T^\infty$.

\section{Numerical tests}
\label{sec:conclusion}

%We have established the local convergence of the nonlinear GSIS under periodic boundary conditions when the Mach number of the homogeneous equilibrium is neither zero nor unity, i.e., $u^\infty \ne 0$ and $(u^\infty)^2 \ne \frac{5}{3}T^\infty$. For fixed Fourier truncation order $N$ and sufficiently small $\varepsilon$, the macroscopic iterates converge to $\bm V^\infty$ with a error decay rate bounded by $C\varepsilon^2$, where $C$ is independent of $\varepsilon$. 
% This bound follows from the $O(\varepsilon^2)$ Lipschitz estimate for the high-order terms in Lemma~\ref{lem:hot-estimate} and the uniform Lipschitz estimate for the macroscopic solution map in Lemma~\ref{lem:macro-inverse}.

To examine how the Knudsen number \(\varepsilon\) and the steady-state Mach number influence the convergence rate of  nonlinear GSIS, we carry out numerical experiments on a one-dimensional periodic domain \(x\in[0,2\pi]\) with the following initial macroscopic fields:
\begin{equation}
  \rho^0 = 1 + 0.5\sin x, \qquad u^0 = u^\infty, \qquad T^0 = 1 + 0.5\cos x, \label{eq:numerical-initial}
\end{equation}
where the steady state is $\bm V^\infty = (1,u^\infty,1)^\top$. We consider $u^\infty = 0$, $\sqrt{5/3}$, and $2$, corresponding to Mach numbers of $0$, $1$, and $\sqrt{12/5}$, respectively. Numerical experiments are performed with different values of $\varepsilon$ in the near-continuum flow regime.
Both the kinetic and synthetic equations are solved using a spectral method to avoid artificial dissipation. The iteration is terminated when $E_\text{abs}/{\|\bm V^n\|_\infty} < 10^{-10}$, where the absolute error is $E_\text{abs} ={\|\bm V^n - \bm V^{n-1}\|_\infty}$.

%          The absolute and relative errors at the $n$-th iteration are defined, respectively, as
% \begin{equation}
%   E_{\mathrm{abs}}^n = \|\bm V^n - \bm V^{n-1}\|_\infty, 
%   %\qquad E_{\mathrm{rel}}^n= \frac{\|\bm V^n - \bm V^{n-1}\|_\infty}{\|\bm V^n\|_\infty}. 
% \end{equation}

\begin{figure}[h]
  \centering
  \includegraphics[width=\textwidth]{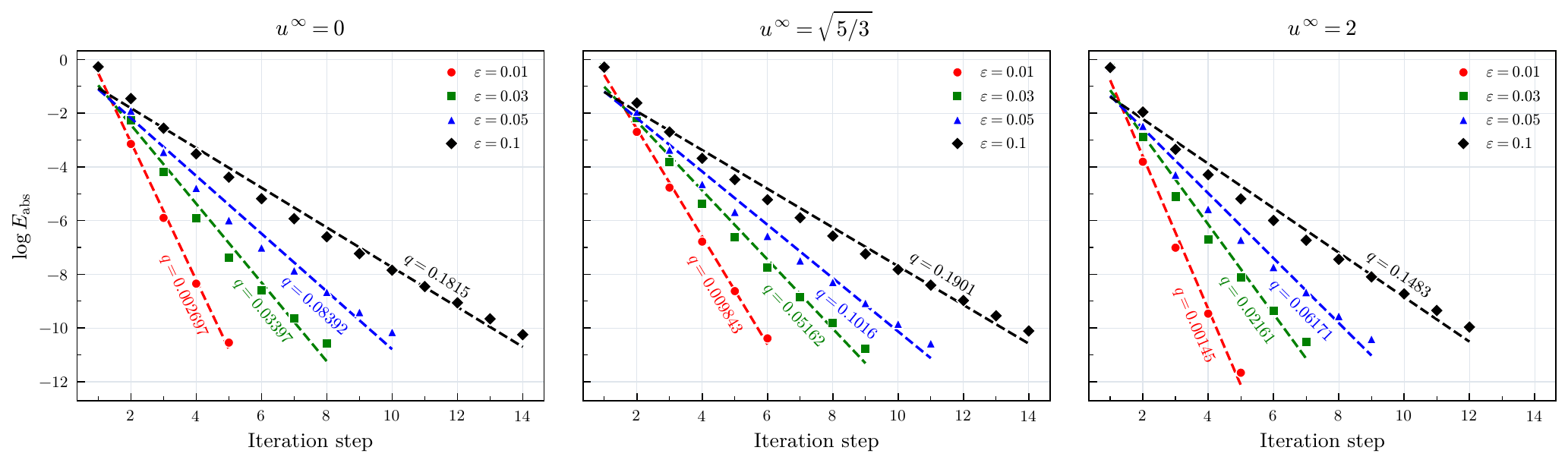}
  \caption{The error decay rate $q$ of the nonlinear GSIS at different $\epsilon$ and $u^\infty$. Symbols denote the numerical results, and lines represent the linear fits $\log {E_\text{abs}} = n\log q + b$.}
  \label{fig:gsis-error}
\end{figure}

\begin{figure}[t]
  \centering
  \includegraphics[width=0.45\textwidth]{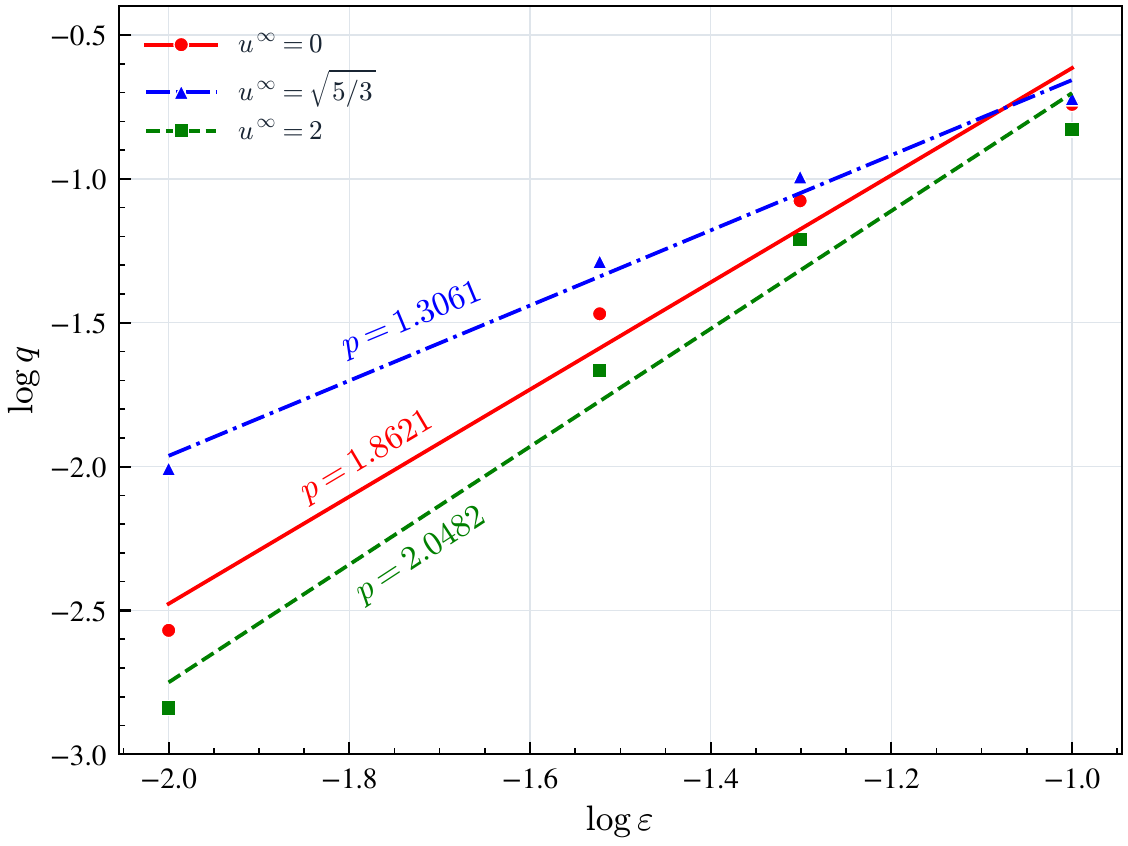}
  \caption{The error decay rate $q$ of the nonlinear GSIS versus $\varepsilon$ for at three different flow velocities. Symbols denote the numerical results, and the lines represent the corresponding linear fits, with $p$ denoting the fitted slope.}
  \label{fig:gsis-convergence}
\end{figure}

For each pair of $\varepsilon$ and $u^\infty$, we estimate the error decay rate $q$ by a linear least-squares fit of $E_\text{abs}$  against the iteration number $n$, in Fig.~\ref{fig:gsis-error}.
To further investigate the asymptotic behavior of the error decay rate $q$ as $\varepsilon \to 0$, we present in Fig.~\ref{fig:gsis-convergence} a log--log plot of $q$ versus $\varepsilon$ for three different $u^\infty$, together with the corresponding linear fits.
%It is seen that, the error decay rate decreases with $\varepsilon$ in all three cases. 
At $u^\infty = 0$ and $2$, the fitted slopes are $1.8621$ and $2.0482$, respectively, indicating an approximately quadratic dependence of $q$ on $\varepsilon$. In contrast, at $u^\infty = \sqrt{5/3}$, the fitted slope is $1.3061$, suggesting an approximately linear dependence.
These numerical results are consistent with the theoretical estimates in Section \ref{sec:2}. 

%of $O(\varepsilon^2)$ for the two non-subsonic cases and $O(\varepsilon)$ for the sonic cases, and further demonstrate the rapid convergence of the nonlinear GSIS in the near-continuum regime.

%\footnote{These values are not exactly 2 or 1 because our theoretical estimates are valid only near the final steady state. For the initial perturbation \eqref{eq:numerical-initial} with an amplitude of 0.5, the flow state lies far from the asymptotic solution.}. 

\section{Conclusions}

In summary, through both analytical and numerical investigations, we show the fast convergence of  nonlinear GSIS in the near-continuum flow regime: the error decay rate varies quadratically with the Knudsen number when the steady flow velocity \(u^\infty\) differs from the sound speed, and linearly with the Knudsen number under the sonic condition. %

It should be noted that the central idea of GSIS has been extended from the deterministic solver to a stochastic solver, which has been successfully applied to accelerate DSMC simulations~\cite{luo2024multiscale, luo2026mixture, deng2026accelerated}. This provides a promising pathway for the efficient simulation of hypersonic flows with chemical reactions and radiation. Its fast-convergence property has so far only been examined heuristically for the linear regime \cite{hu2026analysis}. Future work could aim at a rigorous proof of fast convergence for the stochastic version of GSIS.

\appendix

\bibliographystyle{elsarticle-num}
\bibliography{ref}

\begin{thebibliography}{10}
\expandafter\ifx\csname url\endcsname\relax
  \def\url#1{\texttt{#1}}\fi
\expandafter\ifx\csname urlprefix\endcsname\relax\def\urlprefix{URL }\fi
\expandafter\ifx\csname href\endcsname\relax
  \def\href#1#2{#2} \def\path#1{#1}\fi

\bibitem{su2020can}
W.~Su, L.~Zhu, P.~Wang, Y.~Zhang, L.~Wu, Can we find steady-state solutions to
  multiscale rarefied gas flows within dozens of iterations?, Journal of
  Computational Physics 407 (2020) 109245.

\bibitem{su2020fast}
W.~Su, L.~Zhu, L.~Wu, Fast convergence and asymptotic preserving of the general
  synthetic iterative scheme, SIAM Journal on Scientific Computing 42~(6)
  (2020) B1517--B1540.

\bibitem{Bhatnagar1954}
P.~L. Bhatnagar, E.~P. Gross, M.~Krook, A model for collision processes in
  gases. i. small amplitude processes in charged and neutral one-component
  systems, Physical Review 94~(3) (1954) 511--525.

\bibitem{wang2018comparative}
P.~Wang, M.~T. Ho, L.~Wu, Z.~Guo, Y.~Zhang, A comparative study of discrete
  velocity methods for low-speed rarefied gas flows, Computers \& Fluids 161
  (2018) 33--46.

\bibitem{zhu2021general}
L.~Zhu, X.~Pi, W.~Su, Z.-H. Li, Y.~Zhang, L.~Wu, General synthetic iterative
  scheme for nonlinear gas kinetic simulation of multi-scale rarefied gas
  flows, Journal of Computational Physics 430 (2021) 110091.

\bibitem{zeng2023general}
J.~Zeng, R.~Yuan, Y.~Zhang, Q.~Li, L.~Wu, General synthetic iterative scheme
  for polyatomic rarefied gas flows, Computers \& Fluids 265 (2023) 105998.

\bibitem{zeng2024general}
J.~Zeng, Q.~Li, L.~Wu, General synthetic iterative scheme for rarefied gas
  mixture flows, Journal of Computational Physics 519 (2024) 113420.

\bibitem{zeng2026accelerated}
J.~Zeng, Q.~Li, Y.~Zhang, W.~Su, L.~Wu, Accelerated simulation of multiscale
  gas-radiation coupling flows via a general synthetic iterative scheme,
  Journal of Computational Physics (2026) 115194.

\bibitem{Bird1994}
G.~A. Bird, Molecular Gas Dynamics and the Direct Simulation of Gas Flows,
  Oxford University Press, 1994.

\bibitem{Zhang2024_GSIS}
Y.~Zhang, J.~Zeng, R.~Yuan, W.~Liu, Q.~Li, L.~Wu, Efficient parallel solver for
  rarefied gas flow using {GSIS}, Computers \& Fluids 281 (2024) 106374.

\bibitem{chapman1970mathematical}
S.~Chapman, T.~G. Cowling, The mathematical theory of non-uniform gases,
  Cambridge university press, 1970.

\bibitem{luo2024multiscale}
L.~Luo, L.~Wu, Multiscale simulation of rarefied gas dynamics via direct
  intermittent gsis-dsmc coupling, Advances in Aerodynamics 6~(1) (2024) 22.

\bibitem{luo2026mixture}
L.~Luo, J.~Zeng, Y.~Zhang, W.~Li, Q.~Li, L.~Wu, Enhancing {DSMC} simulations of
  rarefied gas mixtures using a fast-converging and asymptotic-preserving
  scheme, Computer Methods in Applied Mechanics and Engineering 449 (2026)
  118508.

\bibitem{deng2026accelerated}
H.~Deng, L.~Wu, Accelerated {DSMC} method for nonequilibrium chemically
  reacting flows, Acta Aerodynamica Sinica 45 (2026) 1--19.

\bibitem{hu2026analysis}
B.~Hu, L.~Luo, L.~Wu, Analysis of fast-converging and asymptotic-preserving
  {DSMC} boosted by {GSIS} intermittently, Advances in Aerodynamics 8~(1)
  (2026) 35.

\end{thebibliography}
\end{document}